# Single-Device Physical Reservoir Computing for Physiological Sensing and Neuromorphic Hardware Monitoring

*Nithil Harris Manimaran,[1] Dnyanesh Deepak Sarawate,[2] Kevin Nikhilkumar Modi,[2] Zehua Liang,[3] Gavin Heil,[1] Jiaxin Li,[3] Osita Ukwuaba,[4] Susan K. Fullerton-Shirey,[2,5] Cory Merkel,[6] Ke Xu[1,3,7*]*

*[1]Microsystems Engineering, Rochester Institute of Technology, Rochester, NY, USA*
*[2]Department of Chemical and Petroleum Engineering, University of Pittsburgh, Pittsburgh, PA, USA*
*[3]School of Physics and Astronomy, Rochester Institute of Technology, Rochester, NY, USA*
*[4]Electrical and Computer Engineering, Rochester Institute of Technology, Rochester, NY, USA*
*[5]Department of Electrical and Computer Engineering, University of Pittsburgh, Pittsburgh, PA, USA*
*[6]Department of Computer Engineering, Rochester Institute of Technology, Rochester, NY, USA*
*[7]School of Chemistry and Materials Science, Rochester Institute of Technology, Rochester, NY, USA*
**Correspondence and requests for materials should be addressed to K.X. (email: ke.xu@rit.edu)*

## Abstract

Continuous monitoring with edge AI hardware requires temporal signal processing with limited device count, memory, and readout complexity. Physical reservoir computing (PRC) uses intrinsic material dynamics to process temporal signals, but how much computational capability a single device can provide before additional reservoir or readout complexity becomes necessary remains unclear. Here, we combine experiments and physics-based modeling to investigate the capability and task-dependent limits of single-device reservoirs based on dual-gate $WSe_2$ and $MoS_2$ electric double layer transistors (EDLTs). An auxiliary gate adjusts the operating point within the voltage range for volatile operation, while ionic accumulation and relaxation provide nonlinear conductance modulation and fading memory. For ECG arrhythmia classification, matching the input timing to the reservoir relaxation increases experimental accuracy from approximately 76% to 97%, using one physical device, one sampled state per input, and one readout weight applied at every time step. Without the reservoir, the same readout applied directly to the ECG input yields approximately 53% accuracy. Accelerating the reservoir dynamics enables processing at the selected acquisition rate with approximately 95% accuracy in an emulated edge-sensing scenario, without input masking or virtual-node expansion. Ion-transport simulations reproduce the experimental dynamics and show that temporal matching improves accuracy at the same relative noise level, including on the larger ECG dataset. We further introduce single-device physical reservoir computing for detecting neuron faults in a separate spiking neural network, achieving experimental accuracies near 99% for normal-versus-dead and normal-versus-saturated classification of software-generated SNN output spike sequences applied to the device. Simultaneously distinguishing normal, dead-, and saturated-neuron activity is more challenging for the present single-device implementation, while modeling shows that additional reservoir responses can improve class separation. These results demonstrate that a single EDLT with a simple readout can provide high classification accuracy for selected physiological sensing and neuromorphic fault-monitoring tasks, supporting compact implementations with limited reservoir and readout resources.

## Introduction

Continuous sensing systems generate time-dependent signals that often must be interpreted near the point of acquisition.[1] This requirement is particularly relevant to always-on, resource-constrained edge AI systems, including wearable and implantable health monitors, autonomous sensors, and distributed Internet-of-Things devices, where energy, memory, and hardware area are limited and low-latency processing is required.[2–4] In these settings, maximum standalone classification accuracy is not always the only design objective. For example, in long-duration cardiac monitoring, a lightweight front end could continuously screen an ECG signal, flag candidate abnormal events, and transmit selected segments or activate a higher-complexity, more energy-intensive processor or cloud resource for subsequent analysis.[5,6] Such a front end must extract temporal information with minimal buffering, data movement, and computational overhead. Developing physical systems that can perform this transformation using limited device and readout resources is therefore important for continuous edge processing.[7,8]

Reservoir computing (RC) is well suited to temporal information processing because it uses the fading memory and nonlinear response of a dynamical system to transform an input sequence into reservoir states that contain information about both the present input and its recent history.[9,10] Only the output layer is trained, avoiding optimization of the internal recurrent connections required in conventional recurrent neural networks.[10,11] Physical reservoir computing (PRC) instead uses the intrinsic dynamics of a material or device to perform the temporal transformation that would otherwise be calculated on conventional digital hardware. This transformation relies on nonlinearity and fading memory acting together, so that each reservoir state depends nonlinearly on both the present input and its recent history, which distinguishes a reservoir from a static nonlinear mapping of the input.[7,10] PRC has consequently been demonstrated using photonic,[12,13] ferroelectric,[14,15] memristive,[16,17] spintronic,[18,19] redox-active nanocomposite thin films,[20] and ionically coupled systems[21,22] for tasks including speech recognition,[23] motion analysis,[24] and physiological-signal classification.[25] However, high computational performance is commonly obtained by increasing the number and diversity of reservoir responses available to the readout through parallel physical devices, virtual nodes, input masking, temporal multiplexing, or nonlinear readout.[26–29] Although effective, these approaches can require additional devices and interconnects, measurement and storage of more reservoir responses, more complex input encoding, or longer processing time.[7] This tradeoff motivates a complementary question: how much task-relevant temporal information can be extracted from a single physical reservoir before such expansion becomes necessary?

The answer depends not only on the number of reservoir devices or nodes, but also on how effectively their intrinsic dynamics are matched to the temporal structure of the input. Electric double layer transistors (EDLTs) are attractive physical reservoirs because redistribution of mobile ions within the electrolyte produces nonlinear conductance modulation and fading memory.[21,30,31] Two-dimensional (2D) semiconductors are particularly well suited as EDLT channels because their atomically thin channels are highly sensitive to interfacial ion-electron interactions, allowing modest changes in the interfacial ionic distribution to produce orders-of-magnitude conductance modulation.[32–34] Importantly, unlike reservoirs based on faradaic charge transfer,[20] EDLT reservoirs rely on non-faradaic EDL charging; therefore, to maintain transient fading memory for PRC operation, the gate bias must be limited to a range that produces reversible EDL charging/discharging rather than nonvolatile electrochemical reaction. The characteristic ion relaxation time $\tau$, determines how long earlier inputs influence subsequent responses: memory that decays too quickly loses relationships between successive samples, whereas excessively persistent memory can obscure newly arriving information.[10,30,35] Because the information-processing capacity of a reservoir is finite, dynamics associated with nearly instantaneous responses or far-past inputs leave less capacity available for task-relevant temporal dependencies.[36,37] Temporal matching is therefore central to making effective use of a single reservoir before introducing additional physical or virtual nodes.

In addition to temporal matching, real-time processing at the edge requires the reservoir to process successive samples at the rate at which they are acquired.[25,38] Tuning the reservoir dynamics to match this rate allows sequential processing as samples arrive, avoiding the storage, timing control, and delay associated with buffering and replaying the waveform at an altered rate. Whether a single physical reservoir can simultaneously provide sufficient temporal transformation and support real-time processing, and when additional reservoir responses become necessary, remain experimentally unresolved.

Beyond physiological sensing, compact temporal classifiers could also monitor the reliability of neuromorphic hardware. Spiking neural networks (SNNs) are being developed for energy-efficient edge computing, but faults in their neurons can alter spike activity and compromise inference performance.[39–42] Reliable SNN operation therefore requires not only effective hardware for the neural network, but also an efficient monitoring system of neuron activity to identify such faults. In edge systems, this monitoring must share the network’s limited energy and hardware resources. This creates a unique opportunity to use a physical reservoir to assess the operation of another neuromorphic system. To the best of our knowledge, reservoir computing, whether implemented in software or physical hardware, has not previously been applied to detecting neuron faults in a separate SNN.

Here, we combine experiments and physics-based modeling to examine how temporal matching and task complexity determine the capability and limits of a single-device reservoir using dual-gate $WSe_2$ and $MoS_2$ EDLTs with distinct measured relaxation times. For ECG arrhythmia classification, temporal matching in a single $WSe_2$ reservoir enables up to 97% experimental accuracy using a single physical device, one reservoir state per input time step, and a lightweight readout. Accelerating the reservoir dynamics further enables processing at the signal sampling rate with approximately 95% accuracy, demonstrating compatibility with real-time operation in an emulated low-power edge-sensing scenario without input masking, virtual nodes, or temporal multiplexing. For SNN fault detection, a single $MoS_2$ reservoir identifies either dead or saturated faults individually with experimental accuracies near 99%. Simultaneously distinguishing normal activity and both fault types reveals a limit of the present single-reservoir implementation, while modeling illustrates how parallel reservoirs can improve class separation. Together, these results establish the capability and task-dependent limits of single-device reservoirs for two applications in which compact temporal processing could support continuous physiological screening and fault monitoring in neuromorphic hardware.

## Results and Discussion

**Dual-Gate EDLT Reservoir Operation.** Fig. 1a illustrates the dual-gate EDLT architecture employed in this work. The two-gate design enables the transistor operating point to be adjusted separately from the input waveform. This is useful because the gate voltage range available for PRC operation is constrained by two factors: (1) the electrochemical voltage window of the electrolyte, within which volatile ion dynamics are observed, and (2) the identity and intrinsic doping of the channel, which determine the voltage range for maximum conduction modulation. Although electrochemical reactions, which are driven at voltages that exceed the electrochemical window, can produce the *nonvolatile* conductance changes essential for electrochemical random access memory (ECRAM),[43,44] PRC requires reproducible *volatile* ionic relaxation to provide fading memory. Thus, the second gate permits access to the region of the transfer characteristics that provides larger conductance modulation while avoiding electrochemistry. Specifically, gate G1 applies the input waveform, while a constant bias on G2 sets the operating point. With an appropriate G2 bias, the same G1 voltage range accesses a higher transconductance region of the transfer curve (Fig. 1a-iii). Thus, the device response can be increased without increasing the input pulse amplitude. In our experiment, G2 is held constant during each input sequence and therefore does not supply an additional time-dependent signal.

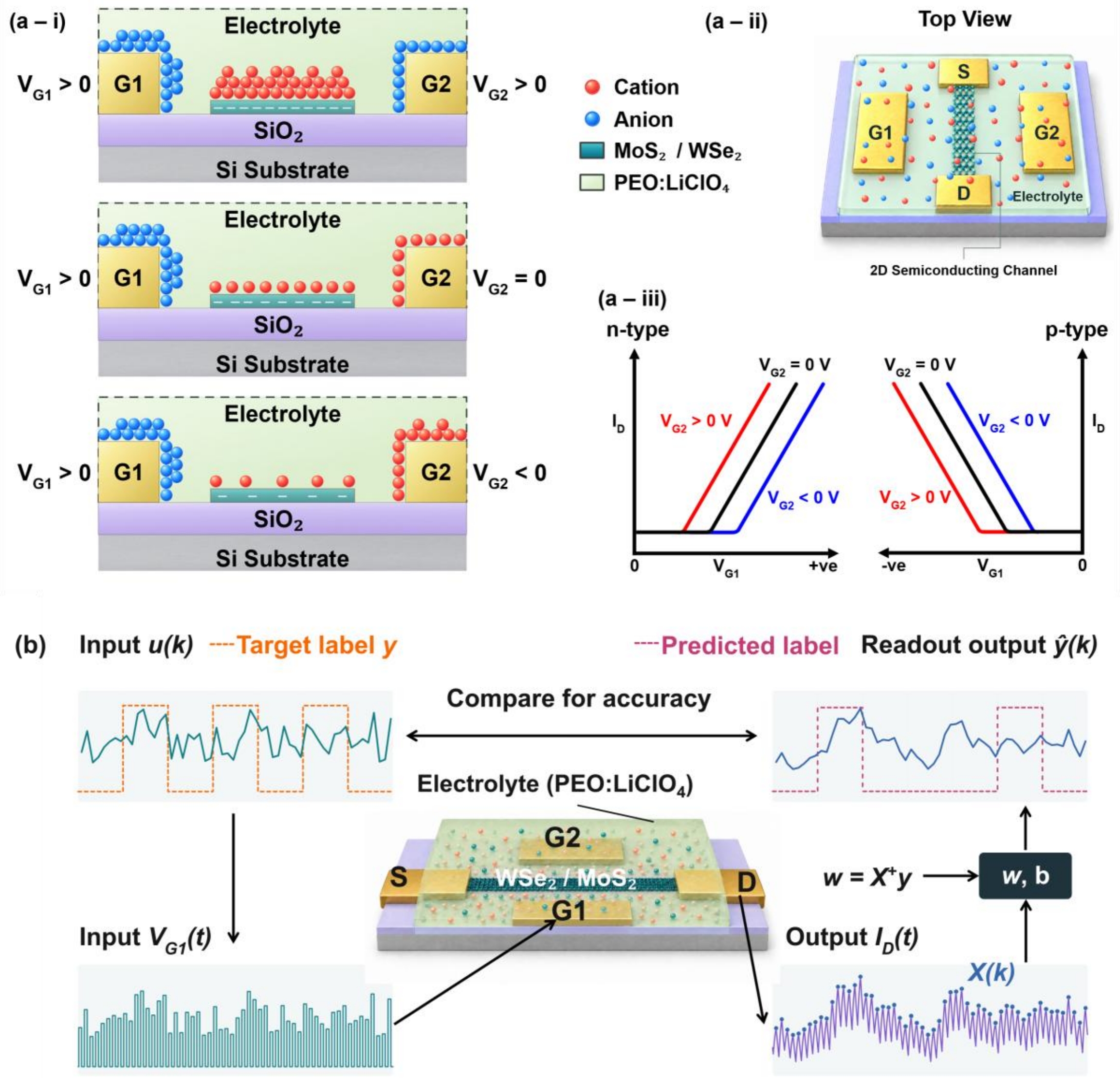

*Figure 1: (a) Operating principle of the dual-gate EDLT reservoir. (i) Cross-sectional schematics showing redistribution of ions at the gate/electrolyte and electrolyte/channel interfaces at different $V_{G2}$ biases that tune the operating point of the $MoS_2/WSe_2$ channels. The schematics emphasize ions participating in EDL formation; ions remaining distributed throughout the bulk electrolyte are omitted for visual clarity. (ii) Top-view device layout with the 2D semiconductor channel, source (S), drain (D), input gate (G1), and auxiliary gate (G2) sharing a common electrolyte. (iii) Schematic transfer characteristics for n- and p-type devices, illustrating the shift in operating point produced by $V_{G2}$. (b) PRC classification workflow. The input sequence $u(k)$, paired with its target label $y$, is encoded as voltage pulses $V_{G1}(t)$ and applied to G1 while G2 is held at a constant bias. The resulting drain current response $I_D(t)$ is sampled once per input pulse to form the reservoir states $X(k)$. The states and target labels are used to determine the linear readout weight $w$ and bias $b$. During inference, the trained readout generates the output $\hat{y}(k)$, from which the predicted label is obtained and compared with the target label to evaluate classification accuracy.*

Fig. 1b summarizes the classification workflow, starting from the upper left with the input sequence from a time-series dataset $u(k)$ and its corresponding label $y$. The input sequence is sampled and applied as voltage pulses $V_{G1}(t)$ to G1, while G2 is held at a constant bias. Because ions redistribute over a finite time, the instantaneous drain current $I_D(t)$ depends on both the present applied pulse and the EDL remaining from earlier inputs. This fading memory allows the device response to encode information about both the present input and its recent history. One current value is sampled per pulse to form the reservoir states $X(k)$, shown at the lower right. These states are trained against the target labels $y$ to determine the readout weight $w$ and bias $b$. During inference, the trained $w$ and $b$ are applied to each successive state to generate the readout output $\hat{y}(k)$, which is then converted into the predicted label shown at the upper right and compared with the target label to evaluate classification accuracy. Each classification therefore uses a single device with one readout weight, without input masking or virtual nodes. In this work, a single-device reservoir thus refers to one physical device providing one reservoir state per input, in contrast to single-node reservoirs that expand one physical node into multiple virtual nodes through input masking and time multiplexing.[26,27]

Optical images and transfer characteristics of the $WSe_2$ and $MoS_2$ devices are shown in Fig. 2a–d. The G2 bias was selected separately for each device to increase the measured current within its input voltage $V_{G1}$ range. For $WSe_2$, $V_{G2} = -3$ V shifts the threshold voltage from −1.86 to −1.55 V and increases the drain current by approximately 20-fold within the selected operating range. For $MoS_2$, a smaller bias of $V_{G2} = 0.5$ V shifts the threshold voltage from 0.59 to −0.14 V and increases the current by approximately 1.5-fold. These results demonstrate operating point adjustment in both devices using $V_{G2}$ without increasing $V_{G1}$. The gate current $I_{G1}$ remains on the order of 1 – 40 pA for $WSe_2$ (Fig. 2c) and 15 – 90 pA for $MoS_2$ (Fig. 2d) across the sweep range, and gate currents of the same order were measured during pulsed operation.

Single-pulse measurements at 305 K establish the temporal response of each reservoir (Fig. 2e–f). With G2 held constant, the drain current increases during the G1 pulse as ions accumulate at the channel interface, then decays as the ionic distribution relaxes after the pulse. As ion mobility is strongly coupled to polymer mobility, the decay is fit using the Kohlrausch–Williams–Watts (KWW) relation,[45] a stretched exponential that describes polymer dynamics. The characteristic relaxation time constants, $\tau$, are $30.66 \pm 1.57$ ms for the $WSe_2$ device and $281 \pm 4$ ms for the $MoS_2$ device, as shown in the insets of Fig. 2e–f. These time constants characterize the reservoirs’ fading memory and determine how strongly earlier inputs influence subsequent responses at a given input rate. Although both devices use the same electrolyte, PEO:$LiClO_4$, $ClO_4^-$ accumulation near the channel surface induces holes in $WSe_2$, whereas $Li^+$ accumulation induces electrons in $MoS_2$. When the ions relax away from the channel, $Li^+$ dissipates on a timescale approximately 9 times longer than $ClO_4^-$, consistent with previous observations in this electrolyte.[45–48] The two devices are used for separate tasks, and this difference is not used as a design variable.

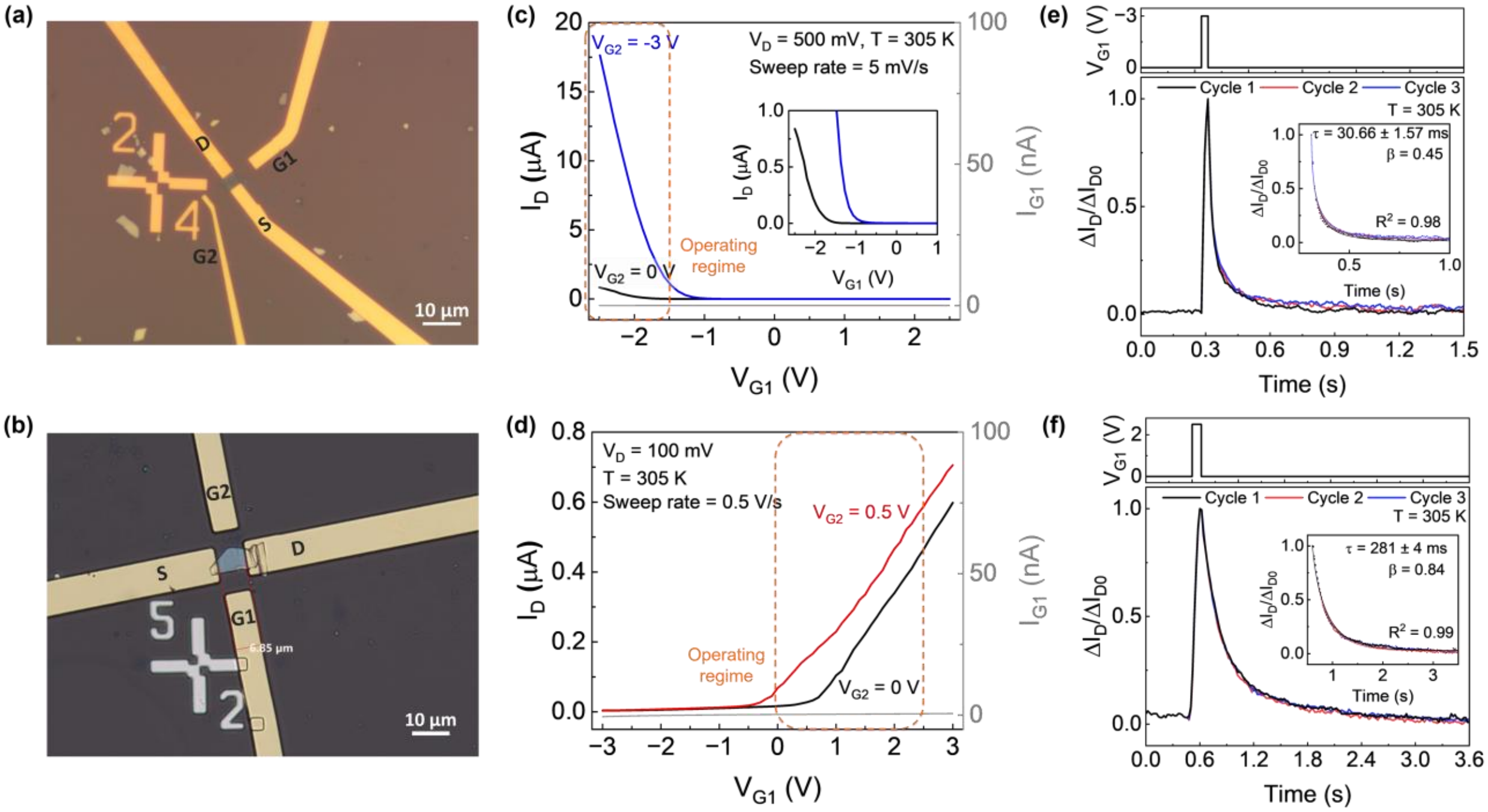

*Figure 2: Dual-gate EDLT characterization; top row, $WSe_2$; bottom row, $MoS_2$. (a, b) Optical images of the fabricated dual-gate EDLTs, showing the source (S), drain (D), input gate (G1), and auxiliary gate (G2); scale bars, 10 μm. (c, d) Transfer characteristics ($I_D$–$V_{G1}$) at 305 K comparing $V_{G2}$ = 0 V with $V_{G2}$ = −3 V for $WSe_2$ ($V_D$ = 500 mV, 5 mV/s) and $V_{G2}$ = 0.5 V for $MoS_2$ ($V_D$ = 100 mV, 0.5 V/s), showing the threshold-voltage shift and increased $I_D$ produced by $V_{G2}$. Dashed boxes mark the reservoir operating regime, the inset in (c) magnifies the subthreshold region, and the gate current $I_{G1}$ is shown on the right axis (gray). (e, f) Single-pulse $I_D$ response at 305 K over three successive cycles, normalized to the peak response ($\Delta I_D/\Delta I_{D0}$), showing ion accumulation during the $V_{G1}$ pulse and volatile relaxation after it. Insets: Kohlrausch–Williams–Watts (KWW) fits giving the relaxation time constant $\tau$ [mean ± standard deviation (SD) over the three cycles], the stretching exponent $\beta$, and the coefficient of determination ($R^2$) of the fit.*

The current decays are closely reproduced over three successive pulses, with cycle-to-cycle variations of approximately 5% for $WSe_2$ and 3.4% for $MoS_2$. The drain current returns to the original baseline current after the removal of the pulse. Such repeatability supports reliable volatile fading memory under the selected operating conditions. Both the response amplitude and its decay must remain consistent so that the same input history produces similar reservoir states during training and inference. Nonvolatile changes and variations between cycles would introduce changes unrelated to the input signal, making classification less reliable with a fixed lightweight readout.

**Temporal Matching and Real-Time ECG Classification.** We next examine how the reservoir relaxation time affects ECG arrhythmia classification (Fig. 3a-i, ii). The task distinguishes normal from arrhythmic heartbeats using ECG segments derived from the MIT-BIH database[49] shared by Zhong et al.[25] In this dataset, the MIT-BIH recordings were resampled at 72 Hz and split into single heartbeats of 50 time steps, yielding 10,000 heartbeats labeled by Zhong et al. as normal or arrhythmic in equal numbers. Each waveform is applied directly to the $WSe_2$ reservoir as a sequence of G1 voltage pulses, without feature extraction preprocessing or input masking (Fig. 3a-iii). We first vary the interval between pulses while keeping the device temperature and pulse width fixed, allowing the effect of temporal matching to be examined using the same device and input waveforms.

At 305 K, the $WSe_2$ reservoir has a $\tau$ of approximately 30 ms. For the temporally matched condition, we therefore use 30 ms ON and 30 ms OFF intervals (Fig. 3a-iv). Note that $\tau$ is defined conventionally as the time required for the drain current to decay by approximately 63% of its initial value.[45,46,50] Therefore, this pulsing condition allows residual ions to persist between inputs, providing the necessary memory for temporal processing. To create a temporally mismatched condition, the ON interval is kept at 30 ms while the OFF interval is increased to 60 ms (Fig. 3a-v), which leads to more relaxation between inputs and weakens the influence of preceding pulses. This comparison isolates the effect of pulse timing on classification under temporally matched and mismatched conditions while keeping the device, input waveforms, and readout architecture unchanged.

The measured current responses show how this change in timing affects the representation of the ECG waveform (Fig. 3b). Because the device, operating point, and input waveforms are identical under both conditions, the nonlinear response to each individual pulse is unchanged, and differences between the two responses arise from the input history retained between pulses. Under matched conditions, the reservoir produces pronounced current modulation across the input sequence, tracking not only the large QRS complexes but also the lower-amplitude P- and T-wave features of the ECG waveform. With the longer OFF time, more of the ionic distribution relaxes before the next pulse arrives, reducing the influence of preceding inputs on the reservoir response. The resulting loss of temporal history limits the information that is retained about relationships between successive time steps. The current modulation, which is enhanced by ionic charge retained from preceding pulses, is also substantially reduced, bringing the weaker responses closer to the measurement noise floor and making small waveform features harder to distinguish. Temporal matching therefore helps preserve both the input history and the signal strength needed for reliable classification.

This difference is reflected in the classification results (Fig. 3c). One current value is sampled per input pulse, and the same trained weight and bias are applied at each time step. The readout parameters and decision thresholds are determined from the training data and fixed during testing/inference. Additional details about the readout implementation are provided in Methods. The temporally matched reservoir achieves approximately 97% testing accuracy, compared with 76% under mismatched conditions. For the experimental temporally matched case, 910 of 947 arrhythmic heartbeats in the test set are correctly identified, corresponding to a sensitivity of 96.1%, a specificity of 98.3%, a precision of 98.3%, and an F1 score of 97.2% (Fig. 4). The lower accuracy under mismatched conditions is accompanied by visibly larger fluctuations in the readout outputs, consistent with the weaker current modulation in Fig. 3b. Thus, adjusting the input timing to the measured device relaxation substantially improves classification using the same single-device architecture.

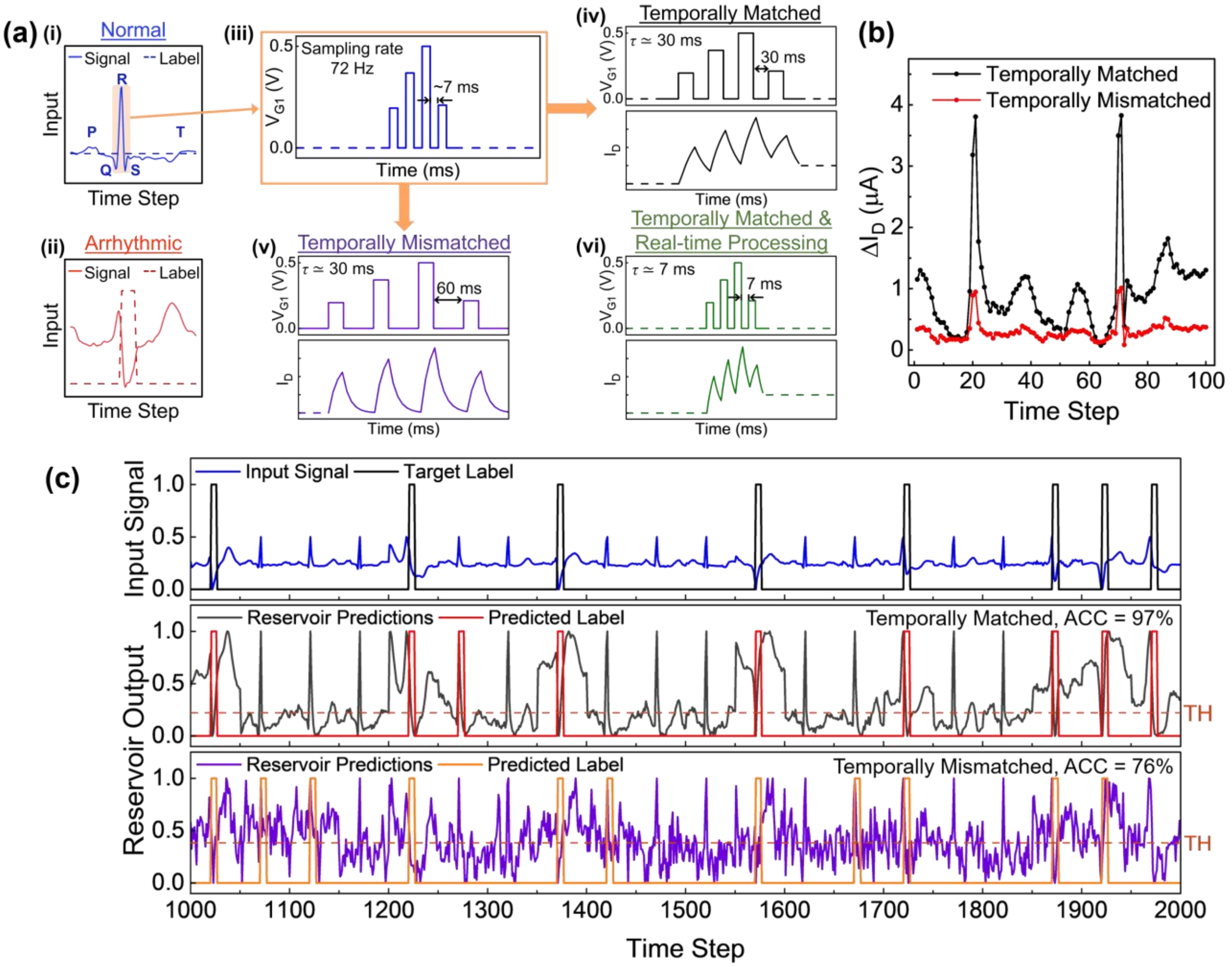

*Figure 3: (a) ECG pulse-encoding scheme: representative (i) normal and (ii) arrhythmic ECG waveforms; (iii) encoding of the ECG signals as $V_{G1}$ pulses at the 72 Hz sampling rate; (iv) temporally matched operation with pulse timing matched to the $WSe_2$ reservoir relaxation time constant; (v) temporally mismatched operation with a longer interval between successive inputs; and (vi) temporally matched real-time processing condition. (b) Experimental $WSe_2$ reservoir responses ($\Delta I_D$-versus-time step) under temporally matched and mismatched conditions, highlighting the loss of temporal history under the mismatched condition. (c) Representative ECG classification sequences showing the input signal, target labels, readout outputs, and predicted labels.*

We next examine whether temporal matching can support real-time processing by adjusting the reservoir dynamics to the rate of incoming data. Ion transport in polymer electrolytes can be tuned over orders of magnitude through changes in polymer chemistry, salt concentration, plasticizer content, and temperature.[51–54] Here, we use temperature to demonstrate how adjusting the reservoir relaxation time enables temporal matching at the acquisition rate. Importantly, the elevated temperature is an experimental choice rather than a fundamental requirement for real-time processing; faster ionic dynamics at room temperature can instead be achieved through electrolyte composition and polymer design, which would remove the need for temperature control. We use the same dataset shared by Zhong et al.[25] for this task. Although down-sampled from the original MIT-BIH recordings, it provides an opportunity to emulate an edge-sensing scenario in which ECG signals are acquired directly at 72 Hz. Such reduced-rate acquisition is attractive for low-power continuous monitoring when useful classification accuracy can be retained with fewer heartbeat segments. In this scenario, successive time steps arrive approximately every 14 ms at the 72 Hz input sampling rate, and each 50-step heartbeat segment, which forms the observation window for one class decision, spans approximately 0.7 s (Fig. 3a-iii). This input interval sets a target reservoir relaxation time of approximately 7 ms, assuming equal ON and OFF intervals as used in the temporally matched measurements at 305 K. In those measurements, the pulse timing of 30 ms ON and 30 ms OFF was set by the device’s relaxation time to study temporal matching, whereas real-time processing additionally requires this timing to match the acquisition interval. To achieve this timing, we increase the device temperature to 315 K, which gives a measured relaxation time constant of approximately 7 ms (Fig. S1c). Successive inputs are therefore applied using 7 ms ON and 7 ms OFF intervals, preserving temporal matching while processing the waveform at the emulated 72 Hz acquisition rate (Fig. 3a-vi). Under these conditions, reservoir states recorded for the same 10 heartbeat segments in a separate measurement run on the same device closely reproduce those used for classification ($R^2 = 0.98$, Fig. S1d). This real-time processing condition with the single $WSe_2$ reservoir achieves approximately 95% testing accuracy. Although slightly below the 97% obtained under the slower temporally matched condition at 305 K, this result still shows that high classification accuracy is retained when the reservoir operates at the acquisition rate. Therefore, the single-device reservoir and sequential readout can support real-time processing in the emulated edge-sensing scenario.

The high ECG classification accuracy of 94 – 97% obtained with one device suggests that appropriately matched ionic dynamics can provide a useful representation of the waveform even with a single reservoir state per input. To examine this interpretation, we use a physics-based ion-transport model to compare the simulated response and classification performance with experiment. The model also allows us to extend the analysis beyond the 2,100-heartbeat signals measured experimentally, a limit of our instrument and experimental setup, to the complete 10,000-signal dataset.

The model extends our previously reported COMSOL EDL capacitor framework[31] to a dual-gate geometry with both gates coupled through a common electrolyte, allowing the experimentally applied $V_{G1}$ and $V_{G2}$ conditions to be reproduced in the model. The model uses a single effective diffusivity for both ions and does not resolve ion-specific relaxation. With the parameters retained from the previous model, the modeled relaxation time is approximately 12 ms. As in the experiment, the temporally matched and mismatched pulse timings were defined relative to this value (12 ms ON/12 ms OFF and 12 ms ON/24 ms OFF). For the real-time condition, the diffusivity was increased so that the modeled relaxation time matched the 7 ms measured at 315 K. Applied G1 voltage pulses drive ion accumulation and relaxation, and the resulting interfacial ion density, $n_{EDL}$, is calculated at each input step. Because this ionic charge controls carrier accumulation in the transistor channel, we compare its evolution with the experimentally measured drain current response. For classification, the normalized ion density is supplied to the same readout procedure used for the experimental current. The detailed model geometry, governing equations, material parameters, and boundary conditions are provided in Methods.

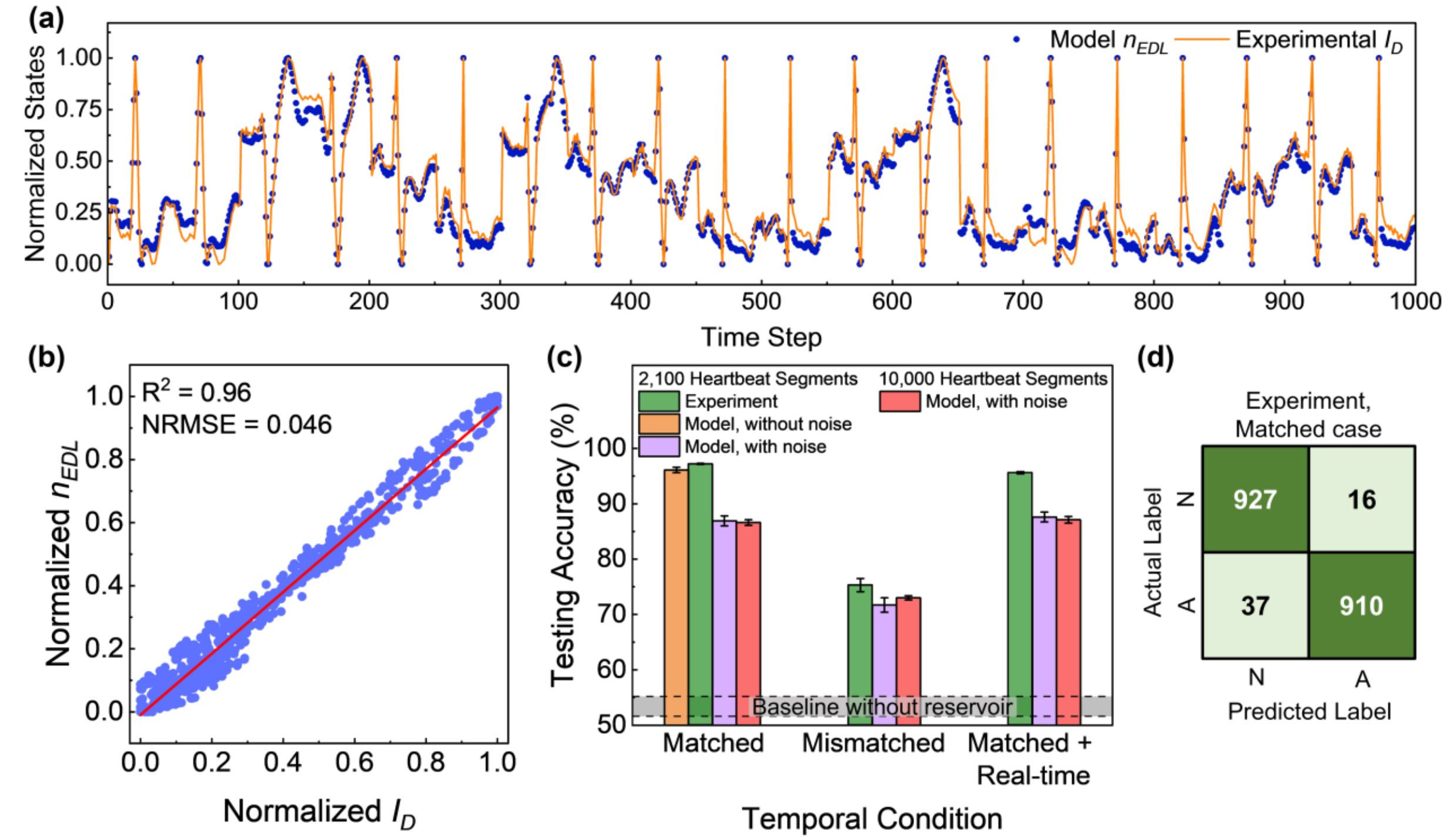

*Figure 4: (a) Comparison of normalized experimental $I_D$ and modeled $n_{EDL}$ over 1000 ECG pulses (20 heartbeats). (b) Correlation between normalized $I_D$ and $n_{EDL}$ showing an $R^2$ of 0.96 and NRMSE of 0.046. (c) ECG testing accuracy for a 10/90 train/test split, under the temporally matched, mismatched, and matched real-time conditions, for the experiment and the model without and with added noise (2,100 heartbeat segments), and the model with added noise (10,000 heartbeat segments). Added noise is Gaussian, with a standard deviation of 0.8% of the peak modeled response in each condition. The shaded band shows the baseline accuracy obtained by applying the readout directly to the input signals without a reservoir. Error bars show the SD over five random train/test partitions. (d) Confusion matrix of the experimental temporally matched case (2,100 heartbeat segments, 10/90 split; 1,890 test heartbeat segments; N – Normal, A – Arrhythmic signal)*

Fig. 4a compares the simulated ion density with the measured drain current over 1000 ECG input steps. The model reproduces the principal features of the experimental response, with $R^2 = 0.96$ and a normalized root-mean-square error (NRMSE) of 0.046 (Fig. 4b). This agreement supports ion accumulation and relaxation as the physical basis of the measured temporal response and justifies using the simulated ion density as the modeled reservoir state. Under temporally matched conditions, the modeled single-reservoir achieves approximately 96% accuracy on the 2,100-heartbeat dataset using the same readout and classification procedure as the experiment (Fig. 4c). For comparison, applying the same readout directly to the input ECG signals without the reservoir yields approximately 53% accuracy (Fig. 4c), close to the 50% expected from random guessing on this balanced dataset. The readout alone therefore cannot distinguish normal from arrhythmic heartbeats, and the reservoir response is what makes the two classes separable. Because the model does not include measurement noise, Gaussian noise was added to the modeled states. Its standard deviation was set to 0.8% of the peak modeled response in each temporal condition, which matches the relative noise level measured on the device. With noise, the modeled accuracy is approximately 87% for the 2,100- and the complete 10,000-heartbeat datasets. The added noise is used to compare the temporal conditions under the same relative noise level and is not intended to reproduce the experimental accuracy. The model thus supports the experimental finding that the ionic response of a single temporally matched device can provide sufficient information for this classification task, with accuracy maintained across the larger dataset.

We also simulated a temporally mismatched case by increasing the interval between pulses, which reduces the modeled accuracy to approximately 72% and 73% for the 2,100- and 10,000-heartbeat datasets, respectively (Fig. 4c). In both cases, allowing more ionic relaxation between successive inputs weakens the retained input history and lowers classification accuracy, consistent with the experimental trend. To separate the contributions of input history and signal amplitude, the OFF interval in the model was varied from 12 to 36 ms at a fixed 12 ms ON time, with noise of 0 to 2.4% of the peak response at each OFF interval (Fig. S2). Scaling the noise to each response keeps the relative noise level the same, so the comparison is not affected by the weaker response at longer OFF intervals. Without noise, the three OFF intervals give similar accuracies of 96 – 97%. With noise, the accuracy decreases as the OFF interval increases at every noise level, for example from ~87% to ~72% and ~64% for OFF intervals of 12, 24, and 36 ms at 0.8% noise. Temporal matching therefore improves classification even at the same relative noise level, which indicates that the input history retained between pulses makes the classification more robust to noise. In the experiment, the measurement noise is fixed while the response amplitude decreases with the OFF interval, so the weaker response lowers the accuracy further. This is consistent with the larger experimental decrease from 97% to 76%. These results use 10% of the data for training and 90% for testing as in Zhong et al.[25]; additional 50/50 and 80/20 train/test splits show the same trends (Fig. S3). In all cases, the split is performed at the heartbeat level because the shared dataset does not identify the patient or recording of each heartbeat, so the reported accuracies reflect classification of unseen heartbeats rather than generalization to unseen patients. The simulations thus support both the high performance achievable with a single reservoir and the importance of matching its relaxation dynamics to the input timing.

Table 1 compares the present results with previously reported digital RC and PRC systems for arrhythmia classification. Because the reported accuracies also depend on how heartbeats are labeled, which patients and recordings are included, and how data are divided between training and testing, they are listed as reported in each study, and the comparison focuses on implementation requirements. Beyond the number of physical and virtual reservoir nodes, input masking, signal preparation, and readout requirements are important when assessing the complexity of a PRC implementation. Reported approaches employ different combinations of filtering, denoising, quantization, and event encoding, together with linear or neural-network readouts implemented in software or hardware. These choices can improve performance or facilitate hardware integration, but their computational and circuit requirements must be considered alongside those of the reservoir itself.

The present EDLT achieves 95 – 97% experimental accuracy using one physical device, without input masking or virtual-node expansion. The device consumes approximately 30 μJ per heartbeat segment at 305 K and 4.6 μJ under the real-time condition at 315 K; these estimates exclude the power used for temperature control. The sampled ECG amplitudes are directly encoded as gate voltages, and classification uses one readout weight applied at every time step, followed by averaging and a single threshold. In reservoirs with multiple nodes, classification depends on both the reservoir states and the trained weights that combine them. With a single reservoir state, there are no states to combine, so the classification accuracy directly reflects the information contained in the single reservoir response. This is an important consideration for resource-constrained PRC: useful temporal processing should arise from the physical reservoir without requiring extensive input transformations or a complex trained readout. In this architecture, the nonlinear transformation and fading memory are supplied by the device dynamics, while the readout converts the resulting responses into class decisions. This is an important consideration for resource-constrained PRC: useful temporal processing should arise from the physical reservoir without requiring extensive input transformations or a complex trained readout. The results demonstrate this possibility for the arrhythmia classification task, with temporal matching enabling high accuracy using limited device and readout resources.

The readout design used here also supports a compact sequential implementation for real-time processing. For each heartbeat, classification requires the running sum, minimum, and maximum of the sampled current and a single comparison after the observation window. The weight, bias, and threshold combine into an equivalent threshold on the normalized mean current. The decision stage could therefore be implemented using an accumulator, minimum and maximum detectors, and a comparator, without storing the complete sequence of reservoir states. Because the heartbeat segments are applied consecutively, the reservoir already processes a continuous input stream and requires no segmentation itself. In this work, the readout windows follow the heartbeat segmentation of the shared dataset. For a continuously sampled signal, they could instead be set by a fixed 50-step interval or a beat detector. Although the readout is performed in software here, this structure provides a practical route to reducing readout circuitry and memory requirements alongside the single-device reservoir. Readout circuits that continuously process reservoir states have been implemented in hardware, supporting operation at the acquisition rate.[25]

**Table 1. Classification accuracy, reservoir size, and processing requirements of reported digital and physical RC systems.**

| RC System | # Total Nodes | Accuracy % | Expt / Model | Mask | Preprocessing | Readout | Real-time Processing | Ref. |
| --- | --- | --- | --- | --- | --- | --- | --- | --- |
| DNN* | 34,160 | 97.14 | M | N | Waveform prep.; Band-pass filtering; Quantization | – | N | Lee[55] |
| ESN | 300 – 4800 | 84.9 – 96.3 | M | N | Waveform prep. | Linear | N | Antoniades[56] |
| CMOS Chip | 640 | 97.3 | E | N | Band-pass filtering; Event encoding | Linear | Y | Bauer[57] |
| ECRAM | 600 | 93.04 | E | N | Waveform prep.; Band-pass filtering; Quantization | ANN | N | Lee[55] |
| Delay RC | 400 | 98 | M | Y | Waveform prep.; Band-pass filtering | Linear | Y | Liang[58] |
| Memristor | 400 | 98.43 | M | N | Band-pass filtering; Event encoding | Crossbar (ANN) | Y | Li[29] |
| Memristor | 49 – 165 | 96.87 – 99.38 | M | Y | Waveform prep. | Linear | N | Yang[59] |
| Memristor | 120 | 96.6 | E | Y | Waveform prep. | Crossbar (Linear) | N | Zhong[25] |
| Memristor | 100 | 98.99 | M | Y | Waveform prep. | Crossbar (Linear) | N | Chen[60] |
| EDL/ Ferroelectric Memcapacitor | 50 | 97.8 | Both | Y | Waveform prep.; Denoising | ANN | N | Jiang[28] |
| Memristor | 30 | 99.2 | E | Y | Filtering / Feature extraction | Linear | N | Li[61] |
| Perovskite | 30 | ~97 | Both | N | Waveform prep.; Denoising; Feature extraction; Peak detection | Linear | N | Zhang[62] |
| Electro-chemical | >2 | 88 | E | Y | Waveform prep.; Baseline correction | Linear | N | Cucchi[63] |
| Memristor | 2 | 98.3 | M | N | Waveform prep.; Baseline correction | Linear | Y | Wang[64] |
| EDLT | 1 | 94 – 97 | Both | N | Waveform prep. | Linear | Y | This work |

* The four-layer DNN is included as a reference neural-network classifier and is not an RC system. Waveform preparation includes segmentation, waveform alignment, and/or resampling, as applicable to each study. This work used the dataset shared in Ref. [25], which was segmented and resampled to 72 Hz; no additional input preprocessing was applied. For this comparison, real-time processing denotes reservoir operation with inputs applied at the acquisition rate of the measured or

emulated signal. Some cited studies define real-time operation differently; Y/N indicates whether the condition defined here was demonstrated, and N does not imply an intrinsic limitation of the device or architecture. (ANN – Artificial Neural Network, DNN – Deep Neural Network, ESN – Echo State Network, E – Experiment, M - Model).

**Neuron Fault Detection in Spiking Neural Networks.** The ability to classify temporal signals with a single reservoir also suggests an application in monitoring the operation of neuromorphic hardware. SNNs are widely investigated for energy-efficient edge computing,[65,66] but the hardware performing the inference can itself develop faults. Prior fault-injection studies have identified dead and saturated neurons as representative failure modes and demonstrated their potential to substantially degrade classification accuracy, particularly in the later hidden and output layers.[39,41] Output-neuron faults are especially consequential because these neurons directly determine the predicted class: suppressed firing can prevent recognition of a class, while excessive firing can bias predictions toward it. Therefore, reliable SNN operation requires not only effective computing hardware, but also monitoring of neuron activity to detect faults that compromise inference. In edge systems, this monitoring must also operate within the limited energy and hardware resources available to the processor. This creates a distinct opportunity for PRC: using a compact dynamical device to detect abnormal activity in another neuromorphic system. To the best of our knowledge, no prior studies have examined the use of software or physical RC systems to detect neuron faults in a separate spiking neural network.

We explore this application by using a single $MoS_2$ EDLT to classify output spike trains from an SNN (Fig. 5a). The EDLT serves as a fault detector, rather than implementing a neuron or synapse within the network. Successive spikes drive ionic accumulation and relaxation, converting the firing pattern into a current response from which a trained readout identifies faulty activity. We evaluate the concept using output sequences from a three-layer SNN performing MNIST digit classification, considering dead- and saturated-neuron faults.

Fig. 5a illustrates the two fault conditions. A dead-neuron fault suppresses an expected spike, replacing a firing event with an inactive state. A saturated-neuron fault produces the opposite error, introducing a spike when the neuron should remain inactive. Each spike sequence contains 50 time steps, with the binary spike sequence applied directly to G1 as voltage pulses while G2 remains fixed. The spike sequences are applied using 100 ms ON and 100 ms OFF intervals, allowing partial ionic relaxation between successive pulses while retaining input history on the timescale set by the $MoS_2$ reservoir’s approximately 281 ms relaxation time. Similar to the ECG task, the $MoS_2$ EDLT drain current is sampled once per input step and passed to a linear readout. The time-resolved readout outputs are averaged over the spike sequence and compared with a threshold to assign the normal or faulty label. Each 50-step spike sequence forms an observation window of 10 s under the present 100 ms pulse timing, which was chosen for this device and scales with the pulse period. Because dead and saturated neurons are persistent faults, they can be detected by a periodic test of this duration, scheduled at set intervals or during idle periods. Training and threshold selection are described in Methods.

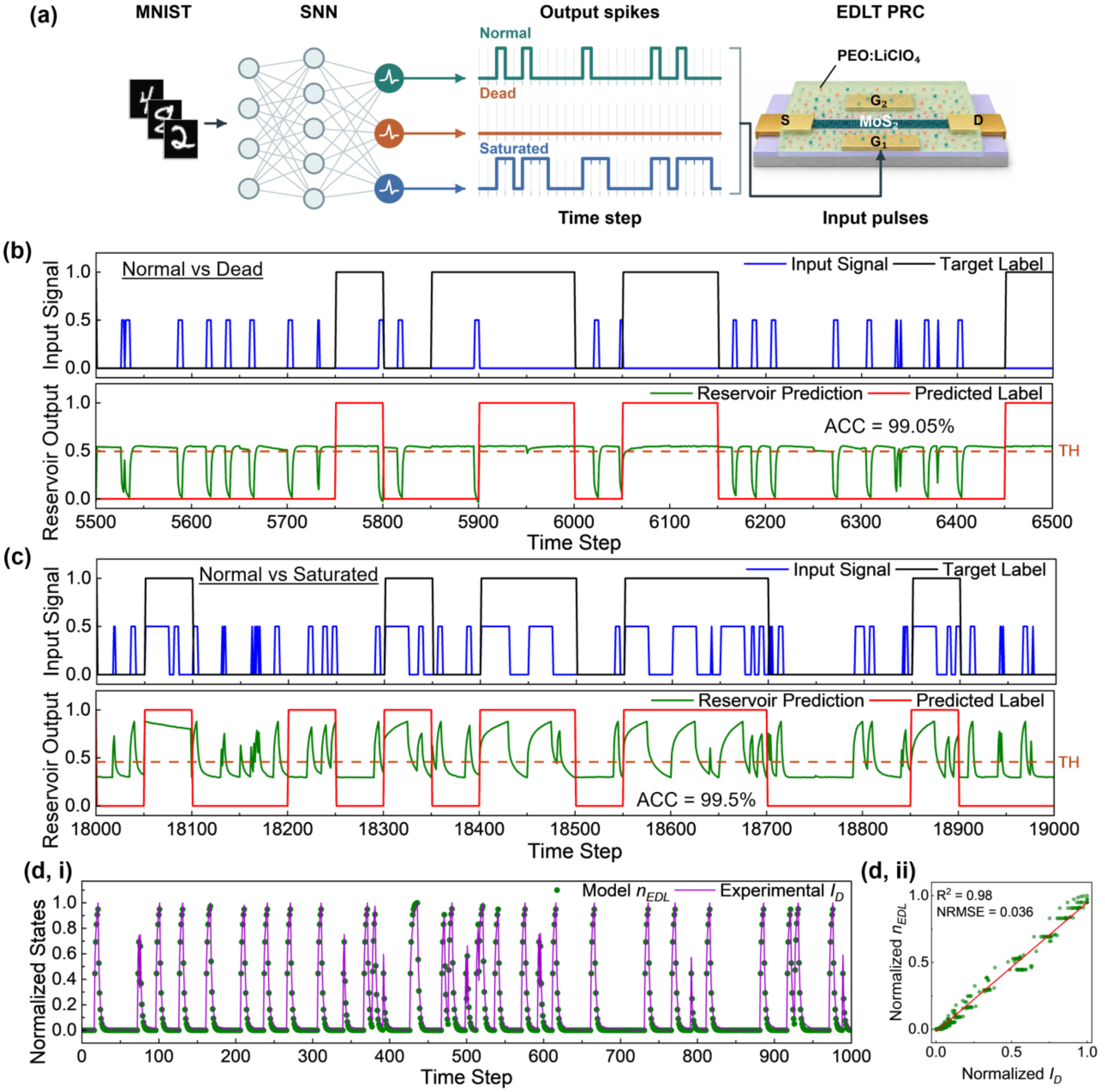

*Figure 5: (a) Schematic of dead- and saturated-neuron faults and corresponding spike-sequence encoding. (b, c) Representative experimental classification sequences for normal-versus-dead and normal-versus-saturated neuron fault detection, respectively, showing the input signals, readout outputs, and target and predicted labels. (d, i) Comparison of normalized experimental $I_D$ and modeled $n_{EDL}$ over 1000 input SNN pulses (20 spike sequences), and (d, ii) the corresponding correlation plot showing an $R^2$ of 0.98 and NRMSE of 0.036.*

We first examine whether a single reservoir can distinguish each fault type from normal activity. Representative experimental sequences show that the predicted labels follow the normal and faulty intervals for both dead-neuron faults (Fig. 5b) and saturated-neuron faults (Fig. 5c). Using 1,330 spike sequences per class, the $MoS_2$ reservoir achieves testing accuracies of approximately 99.1% for normal-versus-dead classification and 99.5% for normal-versus-saturated classification (Fig. 6a). To assess the contribution of the reservoir, the same readout was applied directly to the input spike sequences. Without the reservoir, normal-versus-dead accuracy decreases to 94.9%, whereas normal-vs-saturated classification remains near 99.9% (Fig. 6a). Normal output activity is sparse, so the two faults change the spike sequence very differently. A saturated fault forces each affected neuron to fire at every time step, which adds many spikes regardless of the neuron's normal activity and makes saturated sequences easy to separate even without a reservoir. A dead fault can only remove spikes and has no effect on neurons that were already silent, so dead-fault sequences stay close to normal ones and are harder to separate. These results support a compact monitoring approach for SNNs whose expected failure behavior is dominated by either suppressed or excessive firing. For these applications, one physical reservoir and a simple readout can provide high fault-detection accuracy.

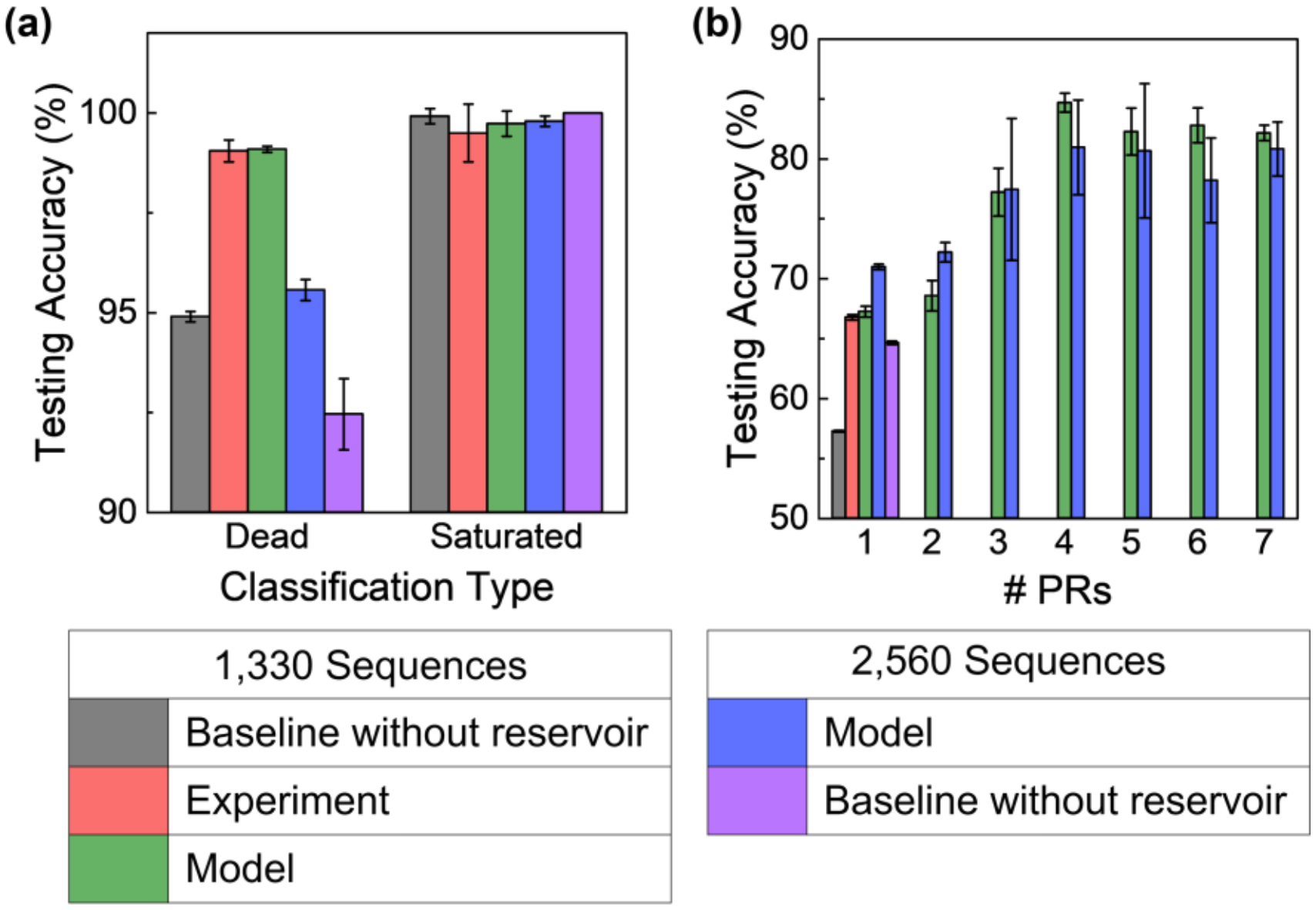

*Figure 6: SNN fault-detection testing accuracy for a 10/90 train/test split. (a) Normal-versus-dead and normal-versus-saturated classification with a single reservoir, for the experiment, the model, and the baseline without a reservoir (1,330 spike sequences per class), and for the model and baseline (2,560 spike sequences per class). (b) Three-class (normal, dead, saturated) classification as a function of the number of parallel reservoirs (PRs), each operated at a different $V_{G2}$, for the model with 1,330 and 2,560 spike sequences per class; the experiment and baseline are shown for a single reservoir. Error bars show the SD over five random train/test partitions.*

Similar to the ECG analysis, we use the ion-transport model to examine whether the ionic dynamics reproduce the high single-reservoir performance and whether this performance persists across a larger dataset. The normalized simulated ion density closely follows the experimental current over 1000 input steps (Fig. 5d-i), with $R^2 = 0.98$ and an NRMSE of 0.036 (Fig. 5d-ii). Applying the same readout procedure to the modeled states yields approximately 99.1% accuracy for dead-fault detection and 99.7% for saturated-fault detection using the same dataset size as the experiment. Extending the analysis beyond the experimentally accessible subset to 2560 spike sequences per class gives approximately 95.6% and 99.8%, respectively (Fig. 6a), compared with 92.5% and 100% for the input sequences without a reservoir. Although dead-fault detection becomes less accurate across the larger dataset, both results support the ability of a single reservoir to identify the individual fault types.

While some monitoring applications target a dominant fault mode, others may require both fault types to be distinguished from normal activity and from each other. We therefore examine a three-class task simultaneously classifying normal, dead, and saturated neuron activity. This task is substantially different from the binary classifications because the two faults change neuron activity in opposite directions: dead faults suppress expected spikes, whereas saturated faults introduce additional firing. Each binary classifier only needs to distinguish one fault type from normal activity. The three-class task requires the same reservoir and readout to distinguish normal activity from both fault types and to identify which fault is present. Under this broader classification requirement, the single-reservoir accuracy decreases to approximately 66.8% experimentally, closely reproduced by the modeled accuracy of 67.3% for the same dataset size (Fig. 6b). Without the reservoir, the three-class accuracy is approximately 57.3% for 1,330 sequences and 64.7% for 2,560 sequences, showing that the reservoir dynamics contribute to separating the fault modes from each other and from normal activity. Even so, the single-reservoir response and readout provide insufficient separation of all three conditions. This comparison defines the scope of the present single-device implementation: it supports accurate detection of either individual fault type, whereas the three-class task would benefit from changes to the operating conditions, reservoir, or readout.

Several approaches could extend this capability, including additional reservoir responses, alternative input encoding, or a more expressive readout. As an illustrative extension, we use the model to examine parallel reservoirs that receive the same G1 input but are operated at different $V_{G2}$. Because $V_{G2}$ sets the operating point, each reservoir produces a distinct ionic response to the same spike sequence and contributes a separate state to the readout. For the dataset containing 1,330 spike sequences per class, accuracy increases from approximately 67% with one reservoir to 82 – 85% with four to seven reservoirs (Fig. 6b). For the complete dataset, accuracy increases from approximately 71% with one reservoir to 81% with five reservoirs, with no further improvement in the larger configurations tested. These results demonstrate that additional reservoir responses can improve class separation, although increasing reservoir count alone does not fully resolve the classification difficulty. This analysis uses a 10/90 train/test split; additional splits and the corresponding training accuracies are provided in Fig. S4–S5.

Together, the SNN experiments and modeling establish where a single EDLT reservoir can serve as a compact fault detector and where additional computational resources become useful. High accuracy for the individual fault types supports monitoring applications with a dominant failure mode. The combined task identifies a limit of the single device implementation, and the parallel-reservoir analysis demonstrates one possible direction for extending its capability. Further optimization of reservoir dynamics, input encoding, and readout design could improve classification of multiple fault conditions.

## Conclusion

This work demonstrates the capability and task-dependent limits of single-device physical reservoirs based on dual-gate $WSe_2$ and $MoS_2$ EDLTs. The auxiliary gate sets the transistor operating point within the input-voltage range used for volatile EDL operation, while ionic relaxation provides fading memory. Temporally matching the input timing to the $WSe_2$ reservoir dynamics enables approximately 97% ECG classification accuracy using one physical device and one readout weight shared across time steps, without input masking or virtual-node expansion. Accelerating the reservoir dynamics retains approximately 95% accuracy at the selected acquisition rate, demonstrating real-time processing in an emulated edge-sensing scenario. Agreement between experimentally measured responses and ion-transport simulations supports the physical basis of this performance, while modeling shows that temporal matching improves accuracy at the same relative noise level, including on the larger ECG dataset.

The SNN task extends this approach toward monitoring the reliability of neuromorphic hardware. A single $MoS_2$ reservoir detects dead- or saturated-neuron faults in software-generated SNN output spike sequences applied to the device with experimental accuracies near 99%, supporting compact monitoring where one fault mode predominates. Online monitoring of SNN hardware was not demonstrated here and would require integration of the reservoir with an SNN chip. Simultaneous classification of normal activity and both fault types exposes a limit of the present single-reservoir implementation, while modeled parallel reservoirs illustrate how additional responses can improve class separation. Together, these results show that useful temporal classification can be achieved with limited device and readout resources when the physical dynamics are suited to the task. The ECG results support a design approach in which temporal matching is established before additional reservoir complexity is introduced, while the SNN results show that the required reservoir resources depend on the classification task. These results are relevant to continuous edge sensing and local hardware diagnostics, where classification accuracy must be considered alongside device count, memory, long-term device stability, and readout requirements.

## Methods

### Device Fabrication

$WSe_2$ field-effect transistors were fabricated on p-type Si wafers capped with 90 nm of $SiO_2$ (University Wafer). Prior to flake deposition, the wafer was diced into $1 \times 1$ $cm^2$ pieces and alignment marks were written directly onto the substrates using a maskless aligner (Heidelberg

MLA150 Direct Write Lithographer). $WSe_2$ flakes were mechanically exfoliated with Scotch tape from a bulk crystal (2D Semiconductors) and transferred onto the substrates. Source, drain, and gate contacts were patterned by electron-beam lithography (EBL, Raith EBPG5150 100 kV) using poly(methyl methacrylate) resist (PMMA-950-A4, 4% in anisole; Kayaku Advanced Materials). Development was carried out in two steps: a 60 s immersion in MIBK:IPA (1:3 by volume), followed by a 60 s rinse in neat IPA. Ti/Au (5/145 nm) contacts were then deposited by electron-beam evaporation (Plassys MEB550S), and liftoff was completed by soaking the sample overnight in acetone.

$MoS_2$ devices were also fabricated on the same type of substrates, which were first treated with an $O_2$ plasma to remove organic surface contaminants and promote adhesion of the exfoliated semiconductor flakes. $MoS_2$ crystals (2D Semiconductors) were then transferred onto the cleaned substrates by Scotch-tape mechanical exfoliation, and few-layer flakes with uniform thickness were identified using optical microscopy. Source, drain, and side-gate electrode geometries were defined by 405 nm direct-write laser lithography (Heidelberg DWL 66+) using a LOR-5A/AZ1505 bilayer resist stack (Kayaku/Merck), followed by development in CD-26 (Dow). Contact metallization consisted of Ti/Au (10/150 nm) deposited by electron-beam evaporation (CHA), after which liftoff was performed in acetone overnight.

## Electrolyte Preparation

The polymer electrolyte was prepared inside an Ar-filled glovebox by dissolving 80 mg of poly(ethylene oxide) (PEO, 110,000 g/mol, Polymer Standard Service) and 9.6 mg of $LiClO_4$ (99.9%, Sigma-Aldrich) in 8.9 g of acetonitrile (99.8%, Fisher Scientific), yielding a 1 wt% solution with an ether oxygen to $Li^+$ ratio of 20:1. Aliquots of 25 – 35 μL were drop-cast over the completed transistors and baked at 50 – 80 °C for 3 – 5 min to evaporate the solvent. After passive cooling to room temperature, a solid electrolyte layer ~1 μm thick remained.

## Electrical Characterization and Testing

Electrical characterization was performed in Lake Shore cryogenic vacuum probe stations, CRX-VF for $WSe_2$ and CRX-6.5K for $MoS_2$. For the $WSe_2$ EDLT, $V_{G1}$ pulses and constant drain bias were applied using the two-channel pulse measure unit (PMU) of a Keithley 4200A-SCS semiconductor parameter analyzer. Gate G2 was held at fixed bias using a source measure unit (SMU) of a Keysight B1500A semiconductor parameter analyzer, while the source was connected to common ground. The measurements were performed at 305 – 315 K and under a chamber vacuum of ~0.5 μTorr. For the $MoS_2$ device, voltages applied to G1 and G2 were supplied using a Tektronix AFG31152 arbitrary function generator, while the source-drain bias and drain-current measurements were controlled and acquired using a Keysight B1500A semiconductor parameter analyzer. All measurements were performed at 305 K and under a chamber vacuum of ~2 mTorr.

For ECG arrhythmia classification, the normalized ECG amplitudes were encoded as $V_{G1}$ pulses ranging from –1.5 V to –3 V and applied to the $WSe_2$ EDLT, while $V_{G2}$ was held at –3 V and drain bias $V_D$ at 0.5 V. Measurements at 305 K used 30 ms ON/30 ms OFF and 30 ms ON/60 ms OFF pulse intervals for the temporally matched and mismatched cases. For real-time processing, the device was operated at 315 K using 7 ms ON/7 ms OFF pulses. For SNN fault detection, binary spike sequences were applied to the $MoS_2$ EDLT as $V_{G1}$ pulses, with spike values of 1 represented by 2.5 V and spike values of 0 by 0 V. $V_{G2}$ and $V_D$ were held constant at 0.5 V and 0.1 V, respectively, and measurements were performed at 305 K using 100 ms ON/100 ms OFF pulse intervals. Prior to each measurement, $V_{G2}$ was held at its corresponding constant bias for 10 – 60 min, allowing the EDL to fully develop and reach steady state before $V_{G1}$ pulsing was initiated.

For the ECG task, the instrument limited each run to 50 heartbeat segments (2,500 pulses), applied in dataset order, corresponding to approximately 150, 225, and 35 s for the temporally matched, mismatched, and real-time conditions, respectively. For the SNN task, the drain-current acquisition limited each run to 22,000 pulses, corresponding to 440 spike sequences and approximately 75 min. No device reset was applied between runs; however, because the EDL partially relaxes during the delay required to reset the instruments, the $V_{G2}$ hold was repeated before each run for both tasks. One drain current value was sampled per input pulse and used as the reservoir state.

Over a period of months, structural changes in the electrolyte were observed via optical microscopy, consistent with the formation of higher-order crystal structures with melting points ($T_m$) of 80 °C < $T_m$ < 150 °C. Such crystalline structures are well known for PEO:$LiClO_4$[52] and can develop over a timescale of months.[67,68] While we expect these structures to decrease ion mobility and cause a gradual change in the baseline current, their formation is slow compared with the 50-step heartbeat segments and spike sequences used for classification. In post-processing, the slowly varying baseline within each run was removed from the ECG measurements with a high-pass filter, and the drain current for both tasks was then min-max normalized within each 50-step heartbeat segment or spike sequence.

## SNN Data Generation

The dataset was generated using a fully connected SNN with a 784–128–128–10 architecture. The network was implemented in snnTorch[69] and trained on the 60,000-image MNIST[70] training set. Each 28 × 28 grayscale image was scaled to [0, 1], flattened into 784-pixel intensities, and applied at every simulation step as input current to the first layer. Each fully connected layer was followed by a layer of leaky integrate-and-fire (LIF) neurons with membrane decay factor $\beta = 0.9$, firing threshold $\theta = 1.0$, and reset by subtraction. The network therefore comprises three LIF layers, indexed 0 – 2: two hidden layers of 128 neurons each and an output layer of 10 neurons, one per digit class. Each spike sequence was simulated for 25 time steps. The network was trained for 10 epochs by backpropagation through time with an arctangent surrogate gradient, using the Adam optimizer (learning rate $10^{-3}$, batch size 128) and a cross-entropy loss on the output-layer membrane potentials at the final time step. At inference, the predicted class was the output neuron with the largest spike count over the 25-step window.

Fault-response data were collected from the first 2,560 images of the MNIST test set, none of which were seen during training. In each experiment, 1,280 of these images were first evaluated by the fault-free network and then re-evaluated in the same order after faults had been injected into a fixed set of output layer neurons. Faults were injected at run time through forward hooks, leaving the trained synaptic weights unchanged. A dead-neuron fault forced the spike output of each affected neuron to zero at every time step. An always-spiking, saturated-neuron fault forced the spike output to one at every time step while leaving the membrane-potential dynamics unchanged. In this work, only output-layer spikes and membrane potentials were retained as single-precision arrays of size 25 by 1,280 by 10, ordered as [time step, image, output neuron]; labels were stored as a 1,280 by 1 integer vector. For reservoir classification, the 25-step output spike train of each neuron was down-sampled to 5 time steps and concatenated from all 10 output neurons, producing a 50-time-step sequence for each image. For each fault type, two fault configurations with different sets of faulted neurons were each applied to a different set of 1,280 images, yielding 2,560 fault-free/faulty sequence pairs. The pairs were randomly divided into training and testing sets, so that the normal and faulty sequence of each image were always assigned to the same set, and the sequences were then shuffled within each set. The experimental measurements used a subset of 1,330 sequences per class.

## Readout Layer Training

Experimental drain-current states and COMSOL-modeled states were processed using a linear readout with a bias term in Python. Each reservoir contributed one feature per time step, with the same readout weights applied across time steps. Samples were randomly divided into training and testing sets using the specified ratios. The analysis was repeated with five random seeds, each assigning a different random selection of heartbeat segments or spike sequences to the training and testing sets, to determine the standard deviations of classification accuracy. All readout parameters and decision thresholds were determined using training data and held fixed during testing. All classification results were obtained from one $WSe_2$ device and one $MoS_2$ device.

For ECG classification, each heartbeat segment comprised 50 reservoir states. The states were min-max normalized within each segment. A heartbeat was classified as arrhythmic when this mean reached a threshold selected on the training set.

For SNN fault detection, readout weights were trained by least-squares regression, with one output for binary classification and three outputs for three-class classification. Binary decisions were obtained by averaging the outputs over each 50-step sample and comparing the mean with a threshold. For three-class classification, the sample was assigned to the class with the largest number of outputs exceeding the threshold. Thresholds were selected to maximize training accuracy.

## COMSOL Modeling

The EDL ion dynamics were modeled using COMSOL Multiphysics following the same approach as previously reported by us,[31] with the model modified to incorporate the dual-gate configuration used in the present work. Ion transport within the electrolyte was modeled by coupling the electrostatics module with a partial differential equation describing the modified Nernst–Planck (mNP) equation, which together with Poisson’s equation (Eq. 2) forms the mPNP model,

$$\frac{\partial c_{\pm}}{\partial t} = \nabla \cdot \left( D_{\pm} \nabla c_{\pm} + D_{\pm} \frac{e}{k_B T} z_{\pm} c_{\pm} \nabla V + \gamma \right) \tag{1}$$

where $c_{\pm}$ is the local ionic concentration ($cm^{-3}$), $D_{\pm}$ is the corresponding ionic diffusivity ($cm^2\ s^{-1}$), $e$ is the elementary charge (C), $k_B$ is the Boltzmann constant (J/K) , $T$ is the absolute temperature (K), and $z_{\pm}$ is the ionic charge number (±1). $V$ is the electric potential (V), which was determined self-consistently from Poisson’s equation,

$$\nabla^2 (-\varepsilon \varepsilon_0 V) = e(c_+ - c_-) \tag{2}$$

where $\varepsilon$ is the relative permittivity of the electrolyte.

To account for the finite ion size at the EDLs, a steric repulsion term $\gamma$ was included in the ion-transport equation,

$$\gamma = D_{\pm} c_{\pm} a_{\pm}^3 \frac{\nabla (c_+ + c_-)}{1 - a_+^3 c_+ - a_-^3 c_-} \tag{3}$$

where $a_{\pm}$ is the ion diameter. This term limits unphysical accumulation of ions at the interfaces by accounting for excluded-volume interactions between neighboring ions. The electrolyte and numerical parameters were also retained from the previous model. $D$ of $10^{-12}\ cm^2\ s^{-1}$ and $a$ of 0.2 nm were used, together with an electrolyte relative permittivity of 10. A 0.1 nm Stern layer, corresponding to one ionic radius, was defined at each electrolyte/electrode interface. The mesh was refined near the Stern layers to ensure convergence. The model incorporates two independently biased gates sharing a common electrolyte, with $V_{G1}$ supplying the input waveform and $V_{G2}$ setting the auxiliary bias. The modeled reservoir state, $n_{EDL}$, was obtained by integrating the net ionic charge-number density from the channel-side Stern layer to the electrolyte midpoint and averaging along the interface, yielding an areal density in ions/$cm^2$. Cations and anions were assigned identical diffusivities and sizes, so reversing the gate polarity produces equivalent responses in magnitude.

**Supporting Information.** Hysteresis, temperature-dependent relaxation, and run-to-run repeatability of the dual-gate EDLTs (Figure S1); modeled ECG testing accuracy as a function of OFF interval and noise level (Figure S2); ECG classification accuracy for additional train/test splits (Figure S3); SNN binary and three-class fault-detection accuracy for additional train/test splits (Figures S4 and S5)

## Acknowledgement

This work was partially supported by the U.S. National Science Foundation under Award No. 2544262. S.K.F.-S., K.N.M., and D.D.S. also acknowledge support from the Penn State MRSEC Center for Nanoscale Science through NSF-DMR-2011839 and NSF-DMR-EPMD-2132006.

$WSe_2$ device fabrication was performed in the University of Pittsburgh Nanofabrication and Characterization Core Facility (RRID: SCR_05124), and services and instruments used in this project were graciously supported, in part, by the University of Pittsburgh. The authors thank Ramana Ranganathan and Dr. Tejasvi Das at the Rochester Institute of Technology for helping create the experimental setup with the AFG for the SNN fault detection task.